\documentclass{iopjournal}
\usepackage{amssymb}
\usepackage{amsmath}
\usepackage{amsthm}

\begin{document}

\articletype{Paper} 

\title{Multisensory decision-making drives distinct aggregations in Paramecium: New collective phenomena and dynamics}

\author{Chaoyi Wei$^1$, Zhichao Liu$^1$, Shuqin Chen$^5$, Qiangzeng Huang$^{1,2}$, Wei Zhong$^{1,2}$, Lu Wang$^{3, 4}$, \\Jianming Chen$^{3,4}$, Yongxiang Huang$^{6, 7}$ and Chi Xiong$^{1,2,4*}$\orcid{000-0002-6230-6334}}

\affil{$^1$College of Physics and Electric Information Engineering, Minjiang University, Fuzhou, 350108, China}

\affil{$^2$Minjiang Collaborative Center for Theoretical Physics, Minjiang University, Fuzhou, 350108, China}

\affil{$^3$College of Geography and Oceanography, Minjiang University, Fuzhou, 350108, China}

\affil{$^4$Fuzhou Institute of Oceanography, Fuzhou, 350108, China}

\affil{$^5$Tianjin Key Laboratory of Low Dimensional Materials Physics and Preparing Technology, School of Science, Tianjin University, Tianjin 300072, China}

\affil{$^6$Center for Marine Meteorology and Climate Change \& College of Ocean and Earth Sciences, \\Xiamen University, Xiamen, 361102, China}

\affil{$^7$State Key Laboratory of Ocean Engineering, Shanghai Jiaotong University, Shanghai, 200030, China}

\affil{$^*$Author to whom any correspondence should be addressed.}

\email{xiongchi@mju.edu.cn}


\begin{abstract}

\vspace{0.2cm}
We combine experimental characterizations and numerical simulations to explore collective behaviors of the model ciliate Paramecium. A novel collective structure named the icicle phenomenon is experimentally identified when paramecium populations undergo rapid proliferation, featuring vertical elongated cell aggregates accumulating near the water surface and growing downward. Three fundamental innate behaviors of paramecium -- chemotaxis, negative gravitaxis, and avoiding reaction -- are proven to be the indispensable drivers of this emergent pattern. Different from classic Active Brownian Particle and Run-and-Tumble models, our numerical framework incorporates a full active sensing-motility actuation strategy that mimics the microbe's real environmental sampling and signal decision process. Corresponding molecular dynamic simulations successfully replicate the experimentally observed horizontal aggregation and icicle collective patterns, and clarify the synergistic interplay of multiple taxic behaviors in generating large-scale self-organized structures.

\end{abstract}

\section{Introduction}
~~~~~~~~~~~~~~~~~

Studies on microbial collective behaviors bring far-reaching practical and theoretical benefits to human society and nature. In healthcare, the sensing and clustering logic of ciliates like Paramecium inspires micro-swimmers for targeted drug delivery, and serves as cell models for investigating human ciliary disorders \cite{Bouhouche2022, Valentine2021}. For environmental protection, mechanisms underlying mass aggregation of algae and protozoa facilitate early warning of algal blooms and bioremediation of polluted water \cite{Hammond2025}. In agriculture and food industry, regulating microbial aggregation extends food shelf life and stabilizes fermentation production \cite{Wang2024}. Beyond applied fields, such studies on collective motions fuel bionic engineering: decentralized swarm robots for rescue and underwater detection are designed by imitating microbes’ self-organized clustering \cite{Wu2022}. Theories of microbial group dynamics also advance active matter physics and uncover the evolutionary transition from single cells to multicellular organisms \cite{Webster2023, Jiang2023, Bruckner2024, Buttenschon2020}.

Paramecium is a unicellular protozoan whose motions are driven by thousands of cilia \cite{Jennings1906, Wichterman2012, VanHouten2023}. Its full repertoire of characteristic motions is termed the ``action system", which governs the relations of Paramecium to its environment, providing a definite reaction combination to any stimulus \cite{Jennings1906}. The primary reactions are chemotaxis, gravitaxis, rheotaxis, galvanotaxis and avoiding reaction. Having been widely adopted as a model organism for over a century, Paramecium remains a central subject of modern research across multiple disciplines. For instance, the recent advances confirm that the avoiding reaction is triggered by a calcium-based action potential, and for this reason, Paramecium is called a ``{\it swimming neuron}" \cite{Brette2021, Elices2023}.  This evocative designation raises a challenging question: can the collective motions of a Paramecium swarm be described by a dynamical network built upon its core action system? Within this network, each individual gathers environmental and conspecific information, and then make a decision governing its subsequent locomotion based on particular taxes or kineses (with certain probability). Note that Paramecium has a unique trait -- it is a highly swift organism yet possesses only a small set of behavioral responses in its action system. The remarkable agility and precision of Paramecium's locomotion highlight its identity as a self-propelled particle, rendering its collective dynamics tractable via statistical mechanics and molecular dynamics (MD) simulations. On the other hand, the limited repertoire of core responses simplifies model construction and the corresponding MD simulation algorithms, while generating distinct, reproducible collective patterns.

In this article, we focus on the collective motions of Paramecium, with particular attention paid to a novel aggregation phenomenon we observed and named ``icicle clustering". We elucidate its formation and evolution using three components of the organism's action system: chemotaxis, gravitaxis and avoiding reaction. This clustering pattern only arises under high population densities, emerging either during natural population booms or artificially elevated concentrations via filtration, in both laboratory and natural aquatic environments. It constitutes a robust collective behavior that can be stably observed in experiments and accurately reproduced by MD simulations built upon our newly developed model adopting an \textit{active sensing–motility actuation} strategy.

This article is structured as follows. Section 2 presents our experimental observations, with detailed documentation of the “icicle clustering” phenomenon, and introduces the three key behavioral traits from the action system that underpin its emergence. Section 3 elaborates on the core strategy and numerical algorithms used to construct our model from these three components. Section 4 summarizes all simulation outcomes, including density patterns, velocity distributions of the icicle clustering and phase diagrams. Section 5 provides the discussion and concluding remarks.

\section{Experimental observations on Paramecium's collective motions}
~~~~~~~~~~~~~~~~~~~~~~~~~~~~~~~~~~~~~~~~~~~~~~~~~~~~~~~~

\subsection{An ``icicle" clustering phenomenon}
~~~~~~~~~~~~~~~~~~~~~~~~~~~~~~~~~~~~~~

\begin{figure}[h!]
\centering
\includegraphics[width=0.95 \linewidth]{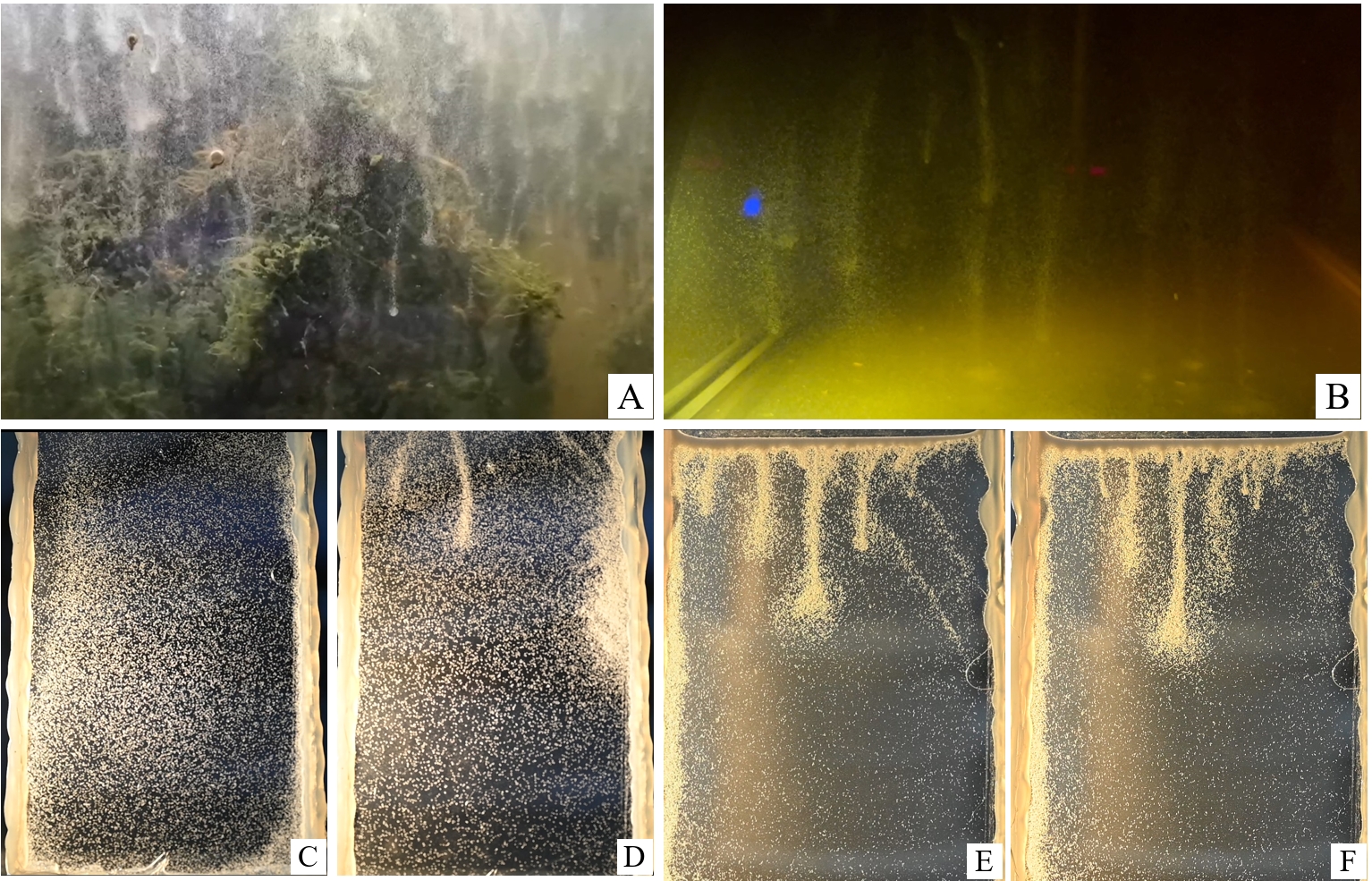}
\caption{Experimental observations of Paramecium ``icicles" in (A) a laboratory ecological tank; (B) a water tank which contains a Paramecium culture; (C-F) a quasi-two-dimensional chamber with large-density Paramecia at different stages of icicle clustering.}\label{fig2-1}
\end{figure}

\begin{figure}[h!]
\centering
\includegraphics[width=0.7 \linewidth]{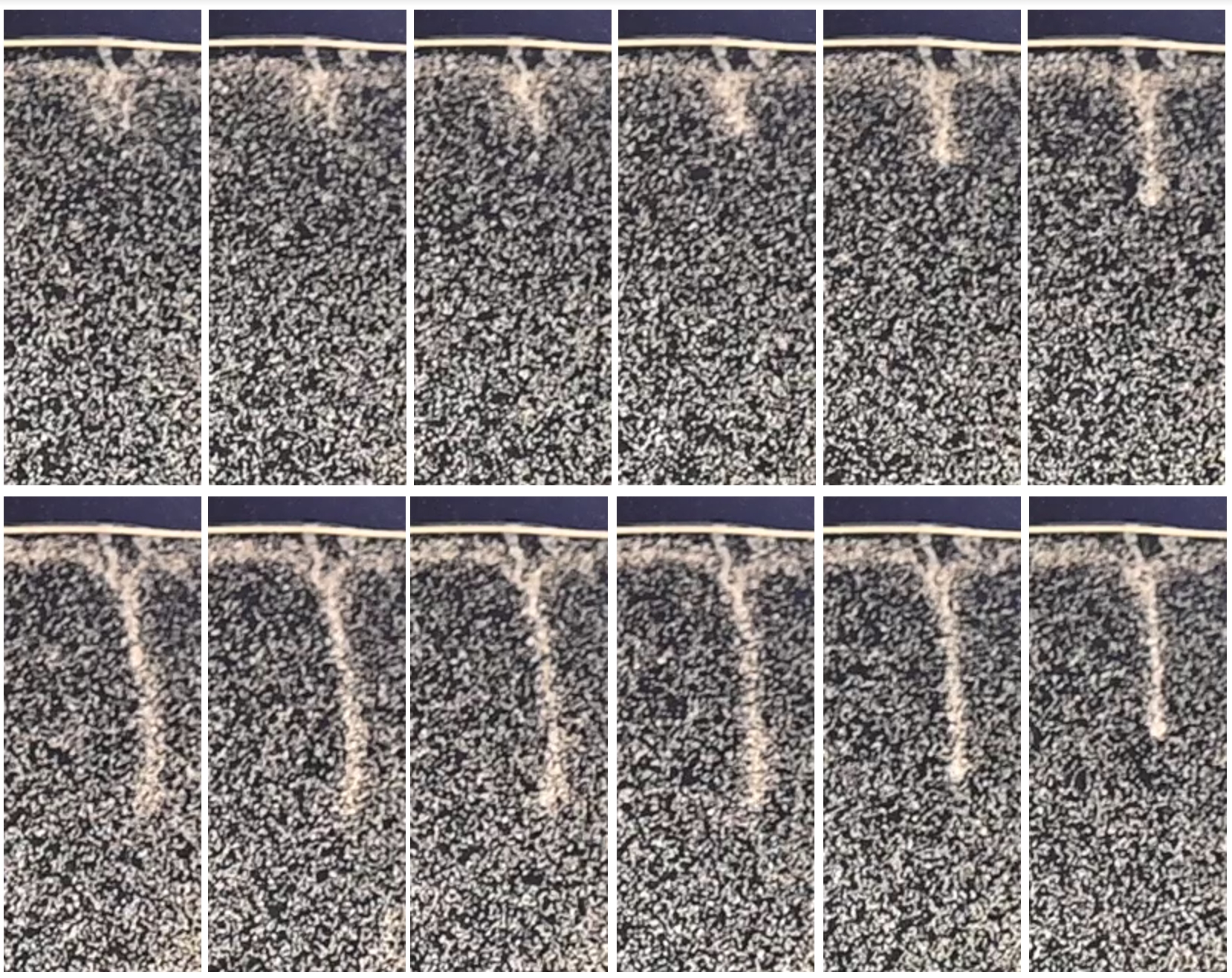}
\caption{Experimental observation of a Paramecium ``icicle" forming near the air-water interface and extending downward in the water (clockwise from up left to down left)}\label{fig2-2}
\end{figure}

As one of the most extensively studied microorganisms in cell biology and zoology, Paramecium has been thoroughly characterized across genetics, genomics and evolutionary research \cite{Wichterman2012, VanHouten2023, Long2023}. As a single-celled organism propelled by thousands of cilia,  it qualifies as a powerful microswimmer, capable of travelling four to five body-lengths per second. This rapid locomotion complicates the analysis of collective dynamics, as each individual's movement couples to surrounding fluid flow and may trigger convection or turbulence -- effects outside the scope of the present work. For analytical simplicity, we therefore prepare Paramecium cultures at carefully chosen cell densities that allow hydrodynamic back-reaction from water to be safely neglected. As emphasized in the Introduction, the density must remain sufficiently high to sustain observable collective behaviors. Under these dual conditions (high population density, negligible fluid convection), a distinct icicle-like aggregation of Paramecium was captured experimentally, as illustrated in Fig.\ref{fig2-1} and Fig.\ref{fig2-2}.

The formation of these clustered structures proceeds through six sequential stages:
i) A dense population of Paramecium cultivated in purified water swims upward toward the air-water interface;
ii) Paramecia accumulate along the liquid surface;
iii) Icicle-shaped aggregates initiate downward growth at discrete surface sites;
iv) These vertical icicle structures continue elongating until reaching a characteristic maximum length;
v) Individual Paramecium detach from the bottom and lateral sides of clusters and resume upward swimming;
vi) Existing aggregates gradually distort, disperse, or merge to generate new icicle clusters.

Fig.\ref{fig2-1}A displays hundreds of elongated, downward-extending icicle clusters, forming a vivid visual signature of Paramecium collective motion, whereas Fig.\ref{fig2-2} tracks the full formation and growth cycle of a single icicle aggregate. A natural question arises: can this unique self-organization be reproduced using established active-matter statistical frameworks, such as the Active Brownian Particle (ABP) model (see the comprehensive review \cite{Romanczuk2012}), the Run-and-Tumble (RTP) model \cite{Nash2010, Solon2015}, the squirmer model of ciliated microswimmers \cite{Ishikawa2024}, or cellular automaton approaches \cite{Iwatani2007, Ogata2008}? To address this gap, we introduce a customized numerical model in the subsequent section that quantitatively captures and rationalizes the icicle collective dynamics, validated via MD simulations. Prior to detailing this model framework, we first dissect which core modules within the Paramecium action system drive this emergent clustering behavior.

\subsection{Ingredients for understanding the icicle clustering phenomena}
~~~~~~~~~~~~~~~~~~~~~~~~~~~~~~~~~~~~~~~~~~~~~~~~~~~~~~~~~~~~~

\begin{figure}[h!]
\centering
\includegraphics[width=0.8 \linewidth]{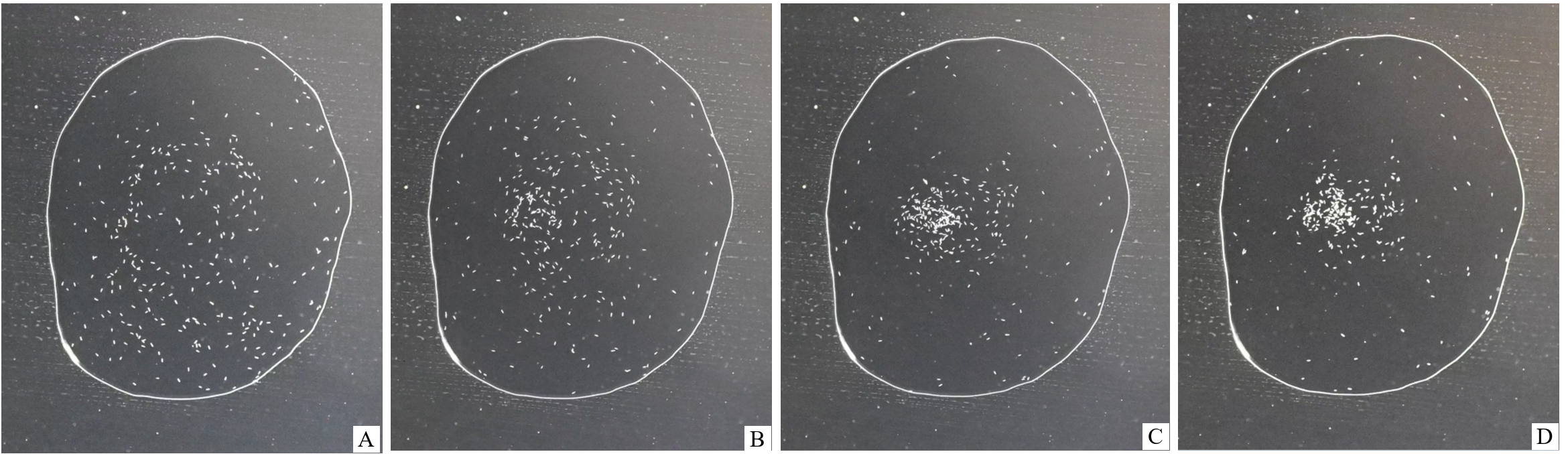}
\caption{Experimental observation: Paramecia form a single-center cluster in a horizontal plane}\label{fig2-3}
\end{figure}

Firstly, a clustering mechanism must be introduced to explain the aggregation phenomena, with chemotaxis (directed motion toward chemical stimuli) serving as a core candidate that generates attractions between individual organisms; Secondly, gravity and buoyancy should be taken into account since the observed icicle clusters involve both ascending and descending locomotion of Paramecium.  Accordingly, negative gravitaxis (locomotion against gravity) of Paramecium plays an indispensable role in interpreting the phenomena,  model construction and numerical simulations. Avoiding reaction also contributes to icicle cluster formation: upon receiving mechanical or chemical stimuli, Paramecium first swims backward, reorients its body, and resumes forward propulsion. Finally, stochastic randomization of swimming direction and speed, a standard feature of classic active particle frameworks, is also incorporated into our model at certain stages. We elaborate the physical relevance of these four core behavioral components below:

(1) \textit{Clustering and chemotaxis} -- As documented in \cite{Jennings1906}, Paramecium locates food sources by detecting and tracking chemical compounds released by decaying organic matter and conspecific cells. Weak acids such as CO$_2$ excreted via cellular respiration act as chemoattractants and drive cells to aggregate. This chemotactic clustering effect can be clearly visualized via experiments conducted in horizontally oriented chambers, as illustrated in Fig.\ref{fig2-3}; quantitative analysis of this phenomenon will be presented in Section 4. In our laboratory setup, Paramecia are transferred into pure water without exogenous food nutrients, so the only chemical gradients detected by Paramecium originate from neighboring conspecifics. This experimental design validates chemotaxis as the dominant attractive force driving aggregation. We note that the timescale of horizontal clustering varies across replicates, and no well-defined characteristic aggregation time can be identified. Partial and multi-centered clusters are also frequently observed under identical experimental conditions; this variability will be further discussed in Section 4.

\begin{figure}[h!]
\centering
\includegraphics[width=0.99 \linewidth]{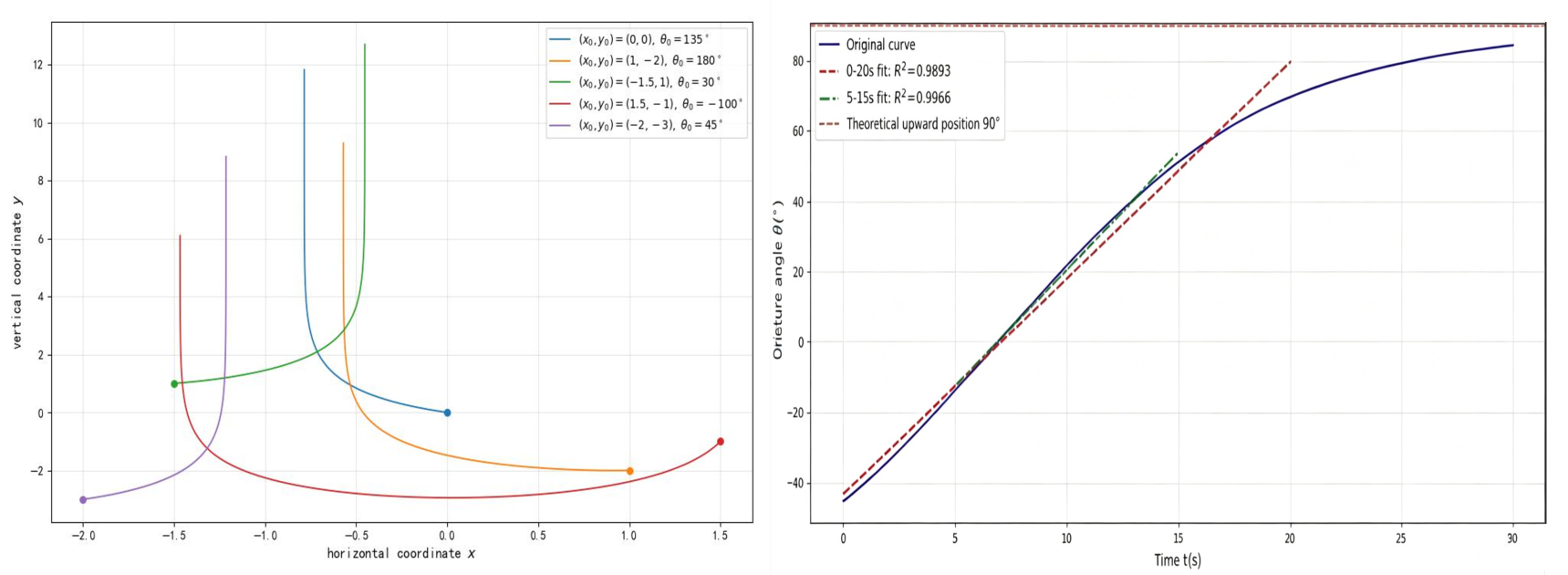}
\caption{Left: Five trajectories with different initial positions ($x_0, y_0$) and orientations ($\theta_0$) by solving Eqn. (\ref{FA}) numerically. Upward motion is manifest at the last stage of each trajectory; Right: Rotations of Paramecium can be linearized by uniformly rotating ones $\Delta \theta \approx \omega t$.}\label{fig2-4}
\end{figure}

(2) {\it Negative gravitaxis} -- Paramecium caudatum exhibits negative gravitaxis purely through a physical mechanism: a posteriorly shifted center of gravity and anteriorly centered buoyancy generate a constant upward-orienting torque, which, combined with forward ciliary propulsion, produces stable upward swimming. This mechanism is quantitatively described by dynamic equations of translation and rotation, fits observed swimming trajectories perfectly, and applies broadly to ciliates including Tetrahymena \cite{Fukui1985, Ooya1992, Roberts2010}.

\begin{eqnarray} \label{FA}
m \ddot{x} &=& -R \dot{x} + P \cos\theta,  \nonumber \\
m \ddot{y} &=& -R \dot{y} + P \sin\theta - \mu g, \nonumber \\
I \ddot{\theta} &=& - n \dot{\theta} + T \cos \theta
\end{eqnarray}
where $m$ and $\mu$ are the mass and the effective mass (in water) of Paramecium, respectively,  $I$ is the moment of inertia of Paramecium, $n$ is the friction coefficient for rotations around the center of gravity and $T$ is the torque produced by the posterior density bias in a Paramecium. Noticing that Paramecium has a tiny moment of inertia, we divide the first two equations in Eqn. (\ref{FA}) by $R$ and the third one by $n$, and neglect the terms $(m/R) \ddot{x}, (m/R) \ddot{y}$ and $ (I/n) \ddot{\theta}$ to obtain
\begin{equation} \label{FA_approxi}
\dot{x} \approx v_p \cos\theta, ~~~\dot{y} \approx v_p \sin\theta - v_g, ~~~ \dot{\theta} \approx k \cos \theta
\end{equation}
where $v_p \equiv P/R, ~v_g \equiv \mu g/R$ and $k \equiv T/n$. Note that $v_p$ and $v_g$ have the dimension of velocity and correspond to the self-propelling and bulk forces (gravity and buoyancy), respectively.  Under the stationary approximation Eqn. (\ref{FA_approxi}) has solutions
\begin{eqnarray} \label{approxi_solution}
\theta (t) &=& 2\arctan(c_0 e^{kt}) -\frac{\pi}{2}, \nonumber \\
x(t) &=& x_0 + \frac{v_{p}}{k}(\theta(t) - \theta_0),   \nonumber \\
y(t) &=& y_0  - \frac{v_{p}}{k} \ln \left(\frac{\cos\theta(t)}{\cos\theta_0}\right) - v_{g}t
\end{eqnarray}
where the parameters $c_0 = \tan(\frac{\theta_0}{2}+ \frac{\pi}{4})$ and $\theta_0$ is the initial orientation angle; $(x_0, y_0)$ are the coordinates of the initial position of a Paramecium. It is not difficult to see that at large $t$, $\theta \rightarrow \frac{\pi}{2}, ~~x \rightarrow $const., and $y \sim y_0 + (v_p - v_g) t$, which shows that the trajectory becomes vertical at large $t$ and the velocity is asymptotically determined by the difference $(v_p - v_g)$. This can be confirmed by numerically solving Eqn. (\ref{FA}). The exact solutions are shown in Fig.\ref{fig2-4}(left) by five trajectories with different initial positions ($x_0, y_0$) and orientations ($\theta_0$). 

However, neither the Eqn (\ref{FA}) nor the numerical solutions can be readily incorporated into the study of collective motions of a Paramecium swarm whose population is usually in the range of 5000 $\sim$ 10000 in our experiments. Therefore simplification has to be done before we can proceed further.  The time evolution of the orientation angle $\theta (t)$ is plotted in Fig.\ref{fig2-4} (right side, for an initial value $\theta_0 = -45^\circ$) and two linear fits are performed for the time intervals [0, 20] and [5, 15], respectively. The fitting equations are $\theta(t)= 6.18 t - 43.47$ for [0,20] with determination coefficient $R^2 = 0.989$ and   $\theta(t)= 6.71 t - 45.94$ for [5, 15] with $R^2 = 0.997$, showing that the organism rotates from $-45^\circ$ to $60^\circ \sim 80^\circ$ with an almost uniform angular velocity. This motivates us to assume that Paramecium takes uniform rotations to approach its vertical body position, i.e., $\Delta \theta \approx \omega t$ where $\omega$ is the average rotation speed of Paramecium. For the example shown in Fig.\ref{fig2-4} (right side), $\omega = 6.18^\circ/s$ or $0.11$ rad/s for $t \in [0,20]$, and $6.71^\circ/s$ or $0.12$ rad/s for $t \in [5, 15]$. This assumption will be implemented in our model and significantly simplify the numerical computations.

(3) \textit{Avoiding Reaction} -- As recorded in \cite{Jennings1906}, upon external stimuli, Paramecium swims backward, rotates toward its aboral side at a fixed deflection angle, and then resumes forward locomotion. This behavioral response is initiated by action potentials generated from voltage-gated calcium channels distributed along its cilia \cite{Brette2021, Elices2023}. Under the high-density conditions adopted in our experiments and simulations, frequent cell-cell encounters are inevitable, which means the avoiding reaction exerts a vital influence on collective dynamics; this response also governs cell behavior when hitting solid boundaries or approaching the air-water interface. Combined with chemotactic attraction, this collision-induced response enables the ``swimming neurons” to form a self-organized dynamical network manifested as large-scale collective motion. Our model explicitly incorporates this mechanism to handle three interaction scenarios separately: cell-cell collisions, contact with vessel boundaries, and movement adjacent to the liquid surface.

In summary, investigating collective dynamics of Paramecium requires a full grasp of its intrinsic action system, which mediates all interactions between the organism and its surrounding environment. Compared with other unicellular species, Paramecium possesses a limited set of  behavioral responses that occur with fixed probabilistic rules, laying a solid foundation for constructing numerical models of its collective behaviors. For the icicle aggregation phenomenon characterized in our experiments, we confirm that three core behavioral module -- chemotaxis, negative gravitaxis, and the avoiding reaction -- are indispensable for model construction. MD simulations built upon this tripartite framework accurately replicate all key experimental signatures, including the distinctive icicle clustering pattern.

\section{Basic attributes and algorithm of simulations}
~~~~~~~~~~~~~~~~~~~~~~~~~~~~~~~~~~~~~~~~~~~~

Besides the three ingredients from the action system of Paramecium, an {\it active sensing-motility actuation} strategy is implemented to guide the motion of each organism such that the collective motions emerge as expected -- In the network consisting of ``swimming neurons", each organism is dynamically connected to others. It actively samples environmental gradients via built-in sensors, integrates (multi-)stimulus to make motility decisions, and regulates ciliary beating to produce adaptive locomotion.  
Therefore, they do have purposes and make corresponding decisions for certain stages of their motions, while random choices and noise are allowed all the time. In Table 1 we list the main parameters and variables used in the model-building (other parameters will be specified below).
\begin{center}
\begin{table}[h!]
\caption{Model parameters and variables}
\begin{tabular}{l|l|l|l}
\hline
\hline
$m$                   & Mass of Paramecium               
& $\boldsymbol{v}_{\text{p}}$      & Self-propelled velocity \\
\hline
$\mu$                 & Effective mass in water          
& $\boldsymbol{v}_{\text{b}}$      & Background flow velocity \\
\hline
$r$                   & effective collision radius             
& $\boldsymbol{v} = \boldsymbol{v}_{\text{p}}+\boldsymbol{v}_{\text{b}}$ & Total velocity \\
\hline
$R_p$                 & Perception radius                 
& $\boldsymbol{a}_{\text{p}}$      & Self-propelled acceleration \\
\hline
$N_{\text{th}}$       & Threshold neighbor number        
& $\boldsymbol{a}_{\text{b}}$      & Background acceleration \\
\hline
$\gamma$             & Stokes friction coefficient      
& $\theta$                         & Orientation angle of Paramecium \\
\hline
$\omega$              & Average rotational velocity       
& $\boldsymbol{r}\in\mathbb{R}^2$  & Position coordinate vector \\
\hline
\hline
\end{tabular}
\end{table}
\end{center} 

As other self-propelled microorganisms, Paramecium has a distinct body axis defining their head-tail direction which forms an angle $\theta$ with the $x-$axis (orientation angle in two-dimensional planes). Therefore the motion of each Paramecium is described by a state ${\bf X}_i = ({\bf r}_i, {\bf v}_i, \theta_i)$ with dynamical equations:
\begin{equation} \label{maineqn}
m \,\ddot{{\bf r}} = {\bf F}_{p} + {\bf F}_{b} + {\bf F}_{f}, ~~~ I \,\ddot{\theta} = M_p + M_b + M_f , 
\end{equation}
where ${\bf F}_{p}, {\bf F}_{b}$ and ${\bf F}_{f}$ are the self-propelling, bulk (gravity and buoyancy) forces and friction respectively, and  $M_p, M_b$ and $M_f$ are the corresponding torques exerted on each Paramecium, with the subscript $i$ being suppressed. The set of equations like (\ref{maineqn}) for all Paramecia generalizes the equation (\ref{FA}) in last section by implicitly including ``self-interactions" among the Paramecium swarm, which should reflect the effects of chemotaxis and avoiding reaction. For motions only involving bulk forces, as mentioned in Sect. 2, a uniform rotation approximation for the orientation angle $\theta$ is assumed to simplify the solution of the second equation in (\ref{maineqn}); For other cases, the evolution of $\theta$ will be specified below. 
In terms of the corresponding accelerations, 
\begin{equation} \label{eqn1}
\dot{{\bf v}} = {\bf a}_{p} + {\bf a}_{b} + {\bf a}_{f} =  {\bf a}_{p} + {\bf a}_{b} - \gamma {\bf v}
\end{equation}
Decomposing ${\bf v}$ into two parts ${\bf v}_{p}$ and ${\bf v}_{b}$,  such that 
\begin{equation}  \label{eqn2}
 \dot{{\bf v}}_p + \gamma {\bf v}_p = {\bf a}_p, ~~~\dot{{\bf v}}_b + \gamma {\bf v}_b = {\bf a}_b
\end{equation}
then ${\bf v} \equiv {\bf v}_{p}+ {\bf v}_{b}$ satisfies the above equation of motion (\ref{eqn1}).  The reason for this decomposition is that during its motion, each Paramecium samples the water, and then decides how to use its self-propelling force to move, and this sampling-and-actuation action asks for specifying the self-propelling force or acceleration ${\bf a}_{p}$ under different situations. Suppose that through an inactivation process, the organisms lose their self-propelling ability, i.e., ${\bf a}_{p}=0$, and one can readily show that ${\bf v}_{p}=0$ if its initial value is set to zero and then, ${\bf v}$ reduces to ${\bf v}_{b}$ which satisfies the second equation of (\ref{eqn2}). 

Since we consider in this work Paramecium's chemotaxis, negative gravitaxis and avoiding reaction (to boundaries and to fellow Paramecium),  its self-propelling acceleration is updated at each time step for three different situations
\begin{equation} \label{3cases}
    {\bf a}_p =\begin{cases}
{\bf a}_{av} & \textrm{avoiding reaction due to collision} \\
{\bf a}_{ch} & \textrm{clustering due to chemotaxis} \\
{\bf a}_{ng} & \textrm{upward motion due to negtive gravitaxis}
\end{cases}
 \end{equation}   
respectively, and how it is updated for each action will be specified below. On the other hand, the ``background" acceleration due to buoyancy and gravity, ${\bf a}_b$, is simply $(\mu/m) \,{\bf g}$. Given the accelerations at certain time step, one can iterate Eqns (\ref{eqn1}) and (\ref{eqn2}) to find the subsequent velocities and positions. The evolution of the orientation angle $\theta$ has been studied in Section 2 for individual Paramecium without interacting with others. Obviously, attractions and collisions from its fellow Paramecia alter the $\theta$-evolution of each organism, according to long-range and short-range cases, respectively,

(1) Avoiding reaction to collisions and boundaries (short-range) -- this is the action of a Paramecium when the organism directly interacts with its conspecifies or the boundaries. For simplicity, we neglect the cases in which Paramecia conjugate or stay on the boundaries.
collisions occur when $d < 2r $, where $d= (\Delta x^2 + \Delta y^2)^{1/2}$ is the distance between two Paramecia. For $d \neq 0$,  the after-collision positions of two Paramecia are, respectively 
\begin{equation}
{\bf r'}_{1} \leftarrow {\bf r}_{1} - \delta \; {\bf e}_d, ~~~
{\bf r'}_{2} \leftarrow {\bf r}_{2} + \delta \; {\bf e}_d
\end{equation}
where $\delta = r-d/2$ and ${\bf e}_d \equiv \Delta{\bf r}/d $ is the unit vector in $({\bf r}_2 - {\bf r}_1)$ direction. The self-propelled velocities are reverted, 
\begin{equation}
{\bf v'}_1 \leftarrow - {\bf v}_1, ~~~~{\bf v'}_2 \leftarrow - {\bf v}_2
\end{equation}
while their self-propelled accelerations, i.e., ${\bf a}_{av}$ in (\ref{3cases}), rotates randomly, 
\begin{equation}
{\bf a'}_{p1} \leftarrow {\bf R}(\theta_{r1}) \cdot {\bf a}_{p1}, ~~~~{\bf a'}_{p2} \leftarrow {\bf R}(\theta_{r2}) \cdot {\bf a}_{p2}
\end{equation}
where ${\bf R}(\theta)$ is the usual two-dimensional rotation matrix parametrized by angle $\theta  \sim U\left(0, 2\pi\right)$. 

\begin{figure}[h!]
\centering
\includegraphics[width=0.95 \linewidth]{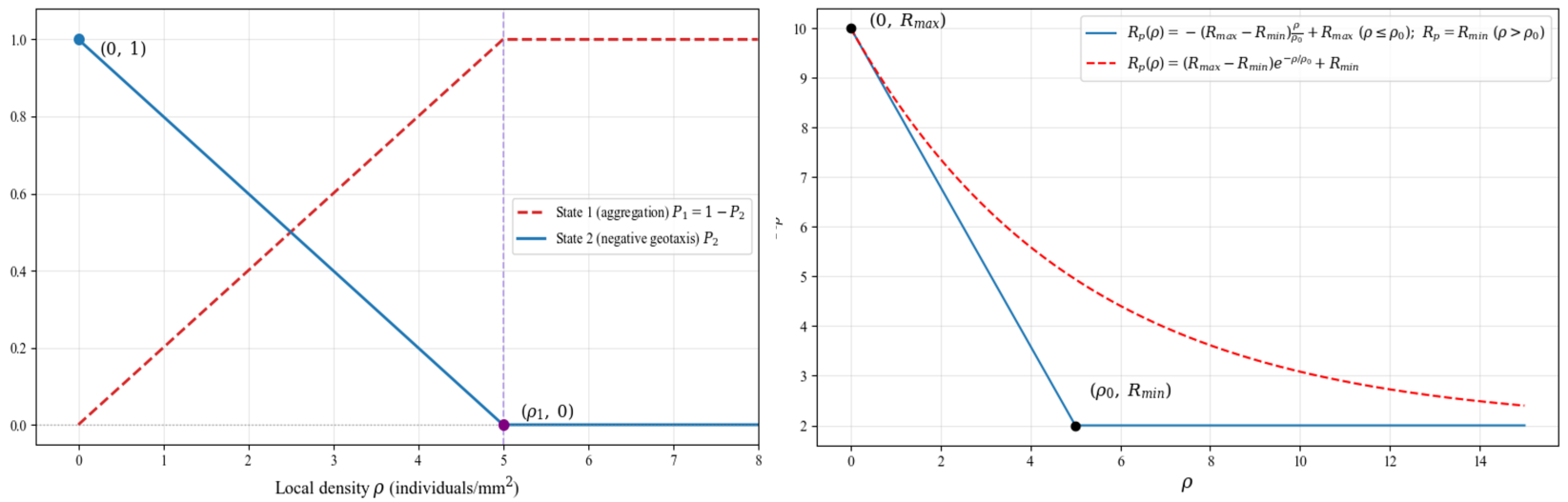}
\caption{Left: The state-selecting probability of Paramecium (State 1: aggregation and State 2: negative geotaxis); Right: The perceptive radius curve of Paramecia -- two methods (linear and exponential) are used in MD simulations. Parameters $(R_{\max}, R_{\min}, \rho_0, \rho_1)$ describe how a Paramecium implements the active sensing-motility-actuation strategy to guide its motion.}\label{fig3-1}
\end{figure}

(2) Clustering or isolation (long-range) -- in this case a Paramecium moves alone at a distance from its conspecifies and the boundaries.  It may choose to keep moving isolatedly, or join a nearby cluster due to chemotaxis. Perception radius, denoted by $R_p$, is introduced as an equivalent force-range to describe Paramecium's chemotaxis. 
Let $U$ denote the set of particles falling within the perception radius $R_p$ of a Paramecium positioned at ${\bf r}$, and let $N$ be the total number of neighboring individuals contained in $U$. The centroid position of the Paramecium swarm inside $U$ is written as ${\bf r}_c$, 
\begin{equation} 
{\bf r}_c =
\frac{1}{N} \sum_{i \in U} {\bf r}_i, ~~~~i=1, 2, \cdots N. 
 \end{equation}  
We introduce a population threshold $N_{th}$ as the decision criterion: with a finite probability, each organism moves toward the local swarm centroid to realize chemotactic attraction toward conspecifics within its perception range $R_p$. During numerical iterations for updating the acceleration vector ${\bf a}_{p}$, the organism's locomotion mode -- either centroid-directed aggregation or independent gravitactic swimming -- depends on the local Paramecium density. We define $P_1$ as the probability of entering the aggregation state (State 1) and $P_2$ as the probability of individual free swimming (State 2), satisfying $P_1 + P_2= 1$ (see the left diagram in Fig.\ref{fig3-1}). Note that we assume a critical local density, $\rho_1$, above which $P_1 =1$ and $P_2 =0$. Linear increasing and decreasing relations are assumed for the selecting probabilities of State 1 and State 2, respectively, when the local density is below $\rho_1$. The accelerations ${\bf a}_{ch}$ of State 1 and ${\bf a}_{ng}$ of State 2 (see (\ref{3cases})) then are updated according to:
\begin{eqnarray}
{\bf a'}_{p} &\leftarrow  |{\bf a}_{p}| \, \frac{{\bf r}_c - {\bf r} }{|{\bf r}_c - {\bf r}|}, ~~~&\textrm{for ${\bf a}_{ch}$, State 1} \nonumber \\
{\bf a'}_{p} &\leftarrow {\bf R}(\omega \Delta t) \, {\bf a}_{p}, ~~~&\textrm{for ${\bf a}_{ng}$, State 2}.
\end{eqnarray}
In our simulations, both the perception radius and the aggregation probability $P_1$ are density-dependent functions of the local Paramecium concentration. As mentioned earlier in Section 2, chemotaxis dominates in driving aggregation in our experiments. Excluding exogenous food resources, the only chemical gradients come from Paramecium itself and neighbouring conspecifies. Therefore it is reasonable to consider that Paramecium's perceptive radius, which measures its perceptive ability,  depends on the local density of the Paramecium swarm.  Two perceptive relations are applied in the simulations as shown in the right diagram of Fig.\ref{fig3-1}. The first one assumes a linear relation between the local density of the Paramecium swarm $\rho$ and the perceptive radius $R_p$,
\begin{equation} \label{linearRp}
R_p (\rho) =\begin{cases}
-(R_{\max}-R_{\min})\frac{\rho}{\rho_0} + R_{\max}, & ~~ \rho \leqslant \rho_0 \\
~R_{\min} & ~~\rho > \rho_0
\end{cases}
 \end{equation}   
where $R_{\max}, R_{\min}$ and $\rho_0$ are the perceptive parameters of Paramecium. The second method uses the same three parameters while assuming an exponential profile for $R_p (\rho)$, 
\begin{equation} \label{expRp}
R_p (\rho) = (R_{\max}-R_{\min}) e^{-\frac{\rho}{\rho_0}} + R_{\min}.
\end{equation}
As expected, (\ref{expRp}) reduces to (\ref{linearRp}) for $\rho \ll \rho_0$. Parameters $(R_{\max}, R_{\min}, \rho_0, \rho_1)$ describe the aforementioned active sensing-motility-actuation strategy that a Paramecium implements when it is relatively far away from others, while the avoiding reaction will take over at the short-distance. Note that we chose simple relations as shown in Fig.\ref{fig3-1} which might be replaced by more complicated ones for describing Paramecium's chemotaxis and state-selecting probabilities. In practice, however, we found that the above choices work accurately and efficiently. 

An analogous boundary treatment is applied when a Paramecium contacts solid chamber walls or the air-water interface: upon hitting rigid boundaries, both velocity ${\bf v}_p$ and acceleration ${\bf a}_p$
undergo sign reversal. At the liquid surface, the vertical velocity component is set to $v_y =0$, while the overall speed magnitude $|{\bf v}|$ is scaled down by a tunable damping coefficient. 

(3) Random rotation (all range) -- to reflect the fluctuation and uncertainty of individual motions, we introduce a random rotation angle 
$\Delta\theta_{\text{noise}} \sim U\left(-\theta_n, \theta_n \right)$ (e.g. $\theta_n = \pi/9$), which leads to a perturbation in the direction of the self-propelled acceleration 
\begin{equation}
{\bf a'}_{p} \leftarrow {\bf R}(\Delta\theta_{\text{noise}}) \, {\bf a}_{p}, 
\end{equation}
where ${\bf R}(\Delta\theta_{\text{noise}})$ is again the two-dimensional rotation matrix parametrized by the random rotation angle 
$\Delta\theta_{\text{noise}}$. 

\section{Simulation results}
~~~~~~~~~~~~~~~~~~~~~~~

We start with results from the two-dimensional horizontal simulations and compare them with the experimental observations shown in Fig.\ref{fig2-3}. The icicle clustering phenomenon is then reproduced by the simulations based on the algorithm presented in the previous section. The corresponding density,  velocity distributions of this collective motion and the parameter set $(R_{\max}, R_{\min}, \rho_0, \rho_1)$.  are obtained. The spacings among the icicle clusters, are found to be related to maximal perceptive radius via a coarse-graining procedure. 

\subsection{Horizontal clustering}
~~~~~~~~~~~~~~~~~~~~~~~

\begin{figure}[h!]
\centering
\includegraphics[width=0.7 \linewidth]{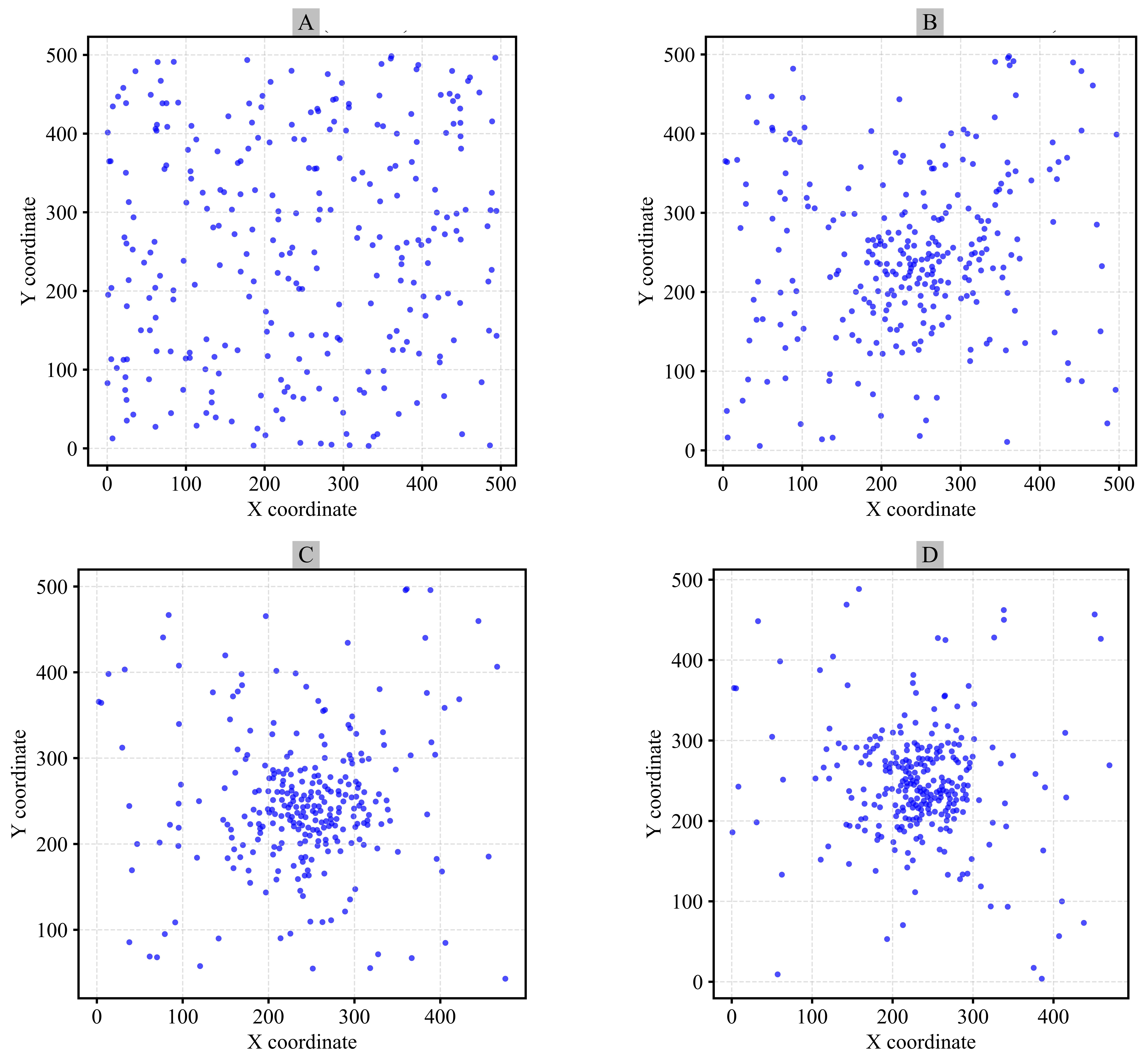}
\caption{Simulation results on horizontal clustering: different stages (A-D) of a single-center clustering of a system with $N=280$ particles on a horizontal $(XY)$-plane.}\label{fig4-1}
\end{figure}

\begin{figure}[h!]
\centering
\includegraphics[width=0.7 \linewidth]{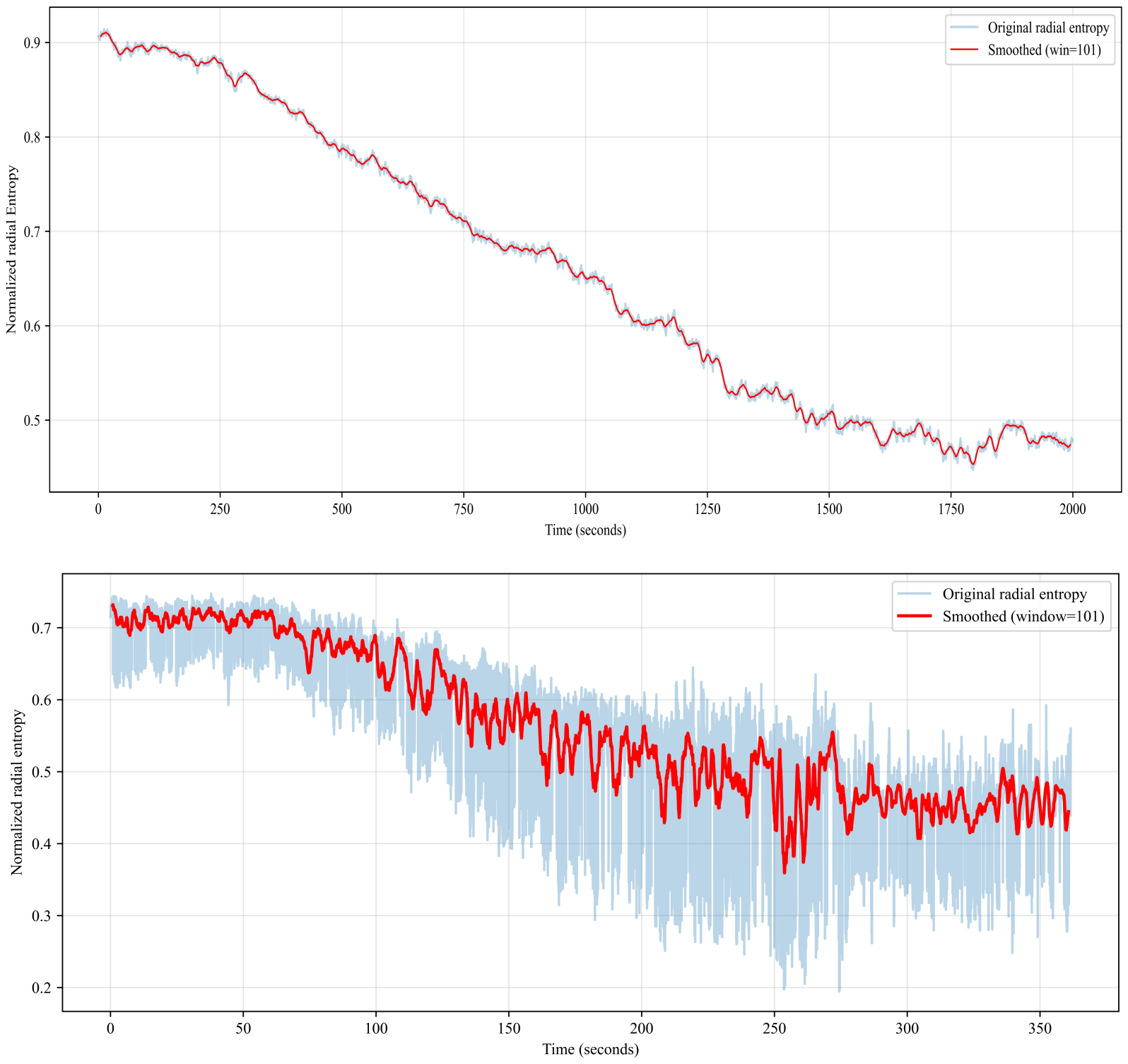}
\caption{Horizontal clustering demonstrated by computing the entropy evolution in the radial direction. Up: simulation ($n_{\textrm{bins}} =20$); Down: experiment. The clustering becomes manifest when the entropy decreases with time in the radial direction.}\label{fig4-2}
\end{figure}

Based on the numerical algorithm detailed in the previous section, MD simulations are carried out to replicate the icicle clustering and other phenomena captured in laboratory experiments. We first conduct two-dimensional horizontal simulations by eliminating the gravitactic term from the governing equations and update rules, thereby excluding gravitational and buoyant forces from the dynamics. Fig.\ref{fig4-1} illustrates the aggregation evolution for a system comprising $N=280$ particles. The clustered structure fully emerges within approximately five minutes (simulation time), consistent with the experimental reference shown in Fig.\ref{fig2-3}. 
The radial aggregation of the Paramecium swarm can be quantitatively validated via spatial entropy defined as 
\begin{equation}
S = - \sum_{i=1}^{n_{\textrm{bins}}} p_i \log_2 p_i
\end{equation}
where the entire horizontal domain is partitioned into $n_{\textrm{bins}}$ concentric annuli of identical area,  and $p_i$ denotes the probability of a particle (Paramecium) resides within the $i$-th ring. Fig.\ref{fig4-2} plots the temporal evolution of normalized radial entropy for both simulation and experimental datasets. The simulated entropy decays from 0.9 to 0.5 over 3 minutes (simulation time), while the experimental counterpart falls from 0.7 to 0.45 within 5 minutes. This matching trend verifies single-center radial aggregation occurs in both simulated and real Paramecium populations. 

\subsection{Icicle clustering}
~~~~~~~~~~~~~~~~~~

\begin{figure}[h!]
\centering
\includegraphics[width=0.95 \linewidth]{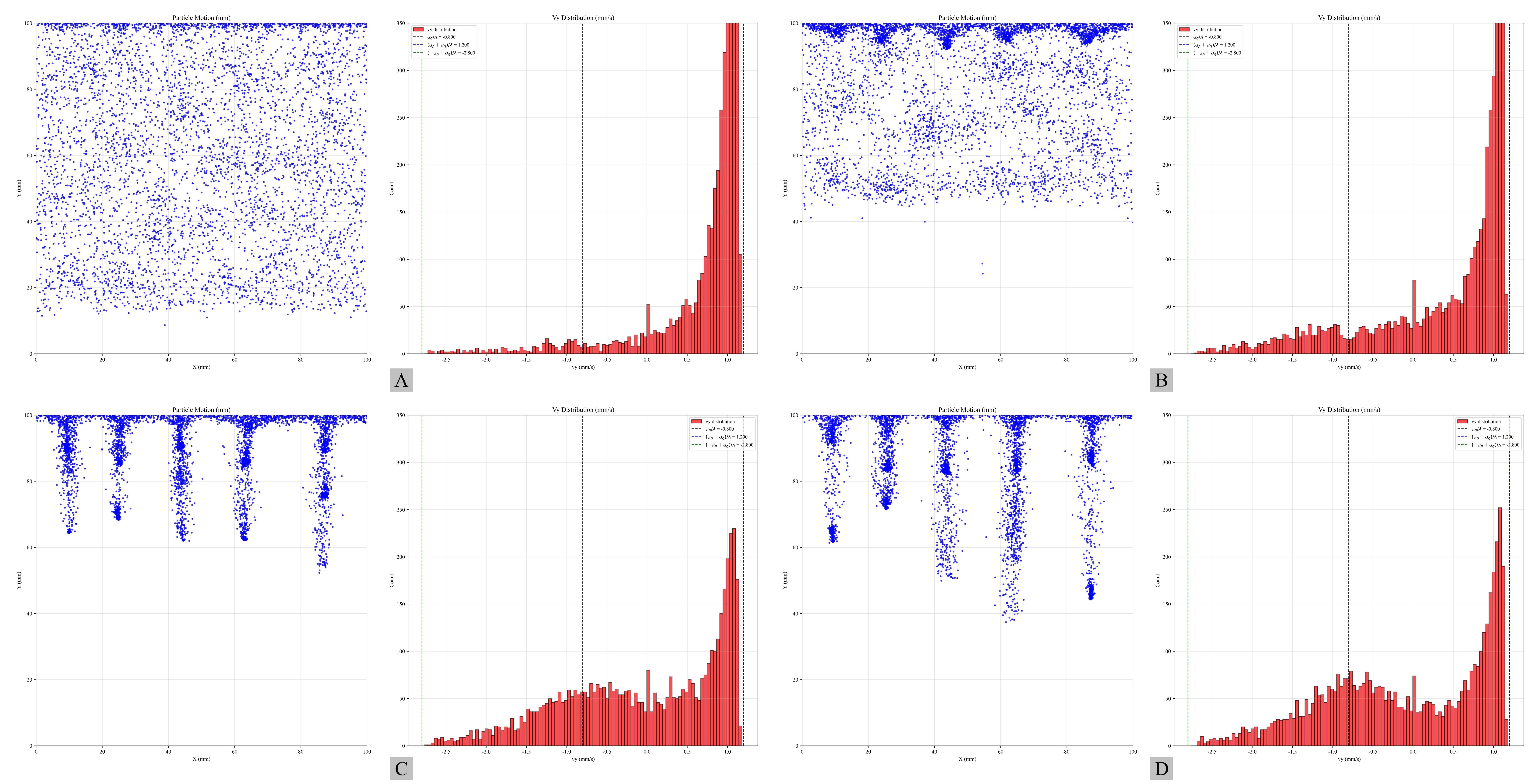}
\caption{A simulation of Paramecium's icicle clustering shows the different stages (A-D) of their formations and evolutions. Left (in blue): particle distribution in position space; Right (in red): velocity distributions in the vertical direction $v_y$.}\label{fig4-3}
\end{figure}

\begin{figure}[h!]
\centering
\includegraphics[width=0.80 \linewidth]{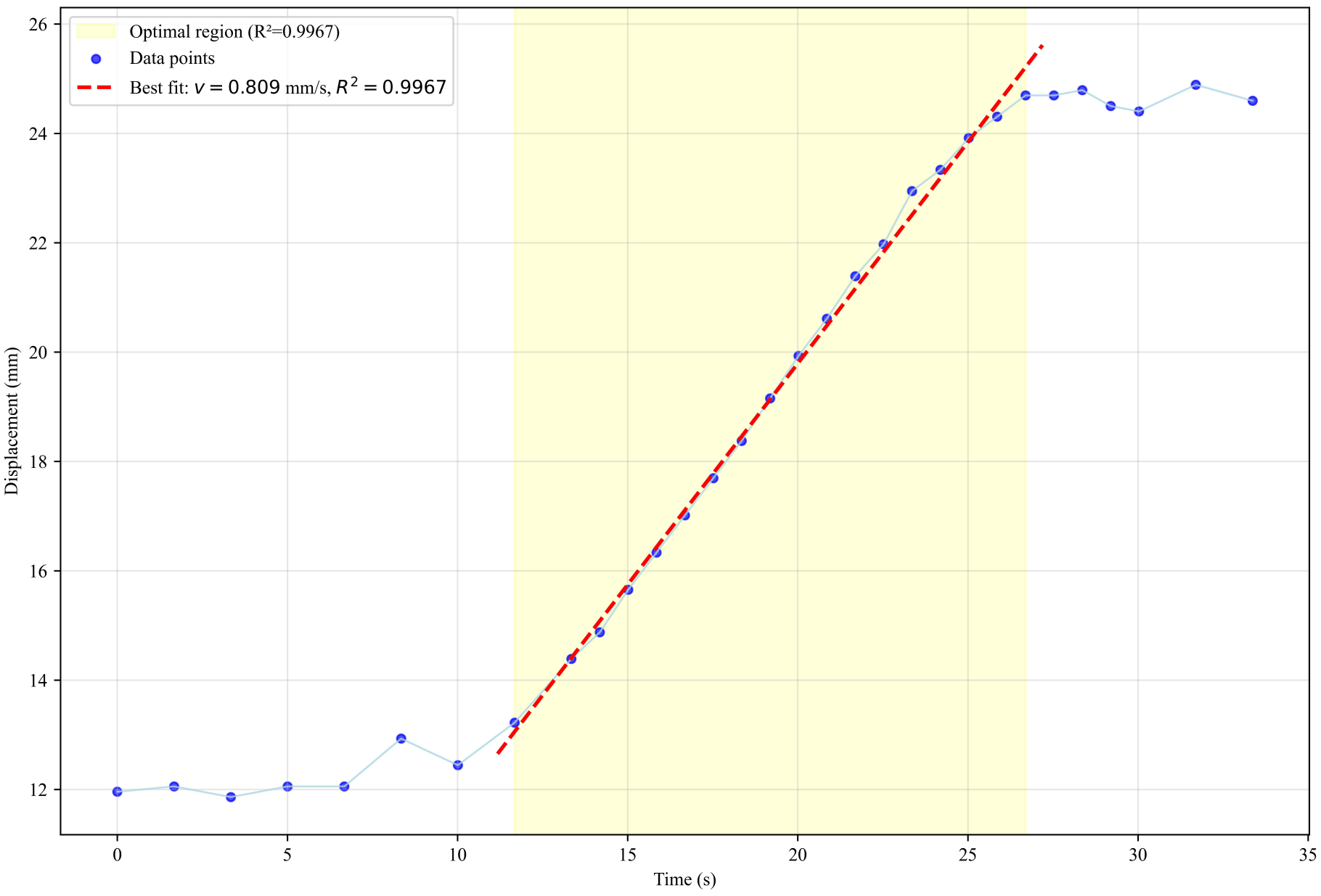}
\caption{Experiment: the growth rate of the icicle cluster and a linear fit for its fast-growing part (in the highlighted region). The best fit yields an icicle descending velocity $v_d = 0.809$mm/s with $R^2 = 0.9967$. }\label{fig4-4}
\end{figure}

For the vertical chamber cases, the icicle clustering phenomena can be reproduced by adding the gravitaxis component in the MD simulations. Fig.\ref{fig4-3} shows a typical emergence and growth of several icicle clusters. Velocity distributions are also plotted in the right panels of Fig.\ref{fig4-3}, which can be compared with the experimental measurement of the growth rate as shown in Fig.\ref{fig4-4}. Note that both the last two velocity plots of Fig.\ref{fig4-3} have three distinct values: i) the maximal descending velocity $v_m = (- |{\bf a}_p| + |{\bf a}_g|) / \gamma = -2.8$mm/s (green dashed line); ii) the peak of the left part with $v_d$ which corresponds the descending speed of the icicles $v_d = - |{\bf a}_p| / \gamma = -0.8$mm/s  (black dashed line); iii) the maximum ascending velocity $v_a = -(|{\bf a}_p| +  |{\bf a}_g|) /\gamma = 1.2$mm/s (blue dashed line). With our parameter setting the descending speed $v_d$ from simulation can be compared to the experimental result as shown in Fig.\ref{fig4-4} where the growth rate of an icicle cluster is measured to be $v_d \approx -0.8$mm/s, and this is consistent with another comparison on the ascending velocity $v_a\approx 1.2$mm/s.

The parameter set $(R_{\max}, R_{\min}, \rho_0, \rho_1)$ can be obtained by matching the simulation results with the experimental ones. For example, with $N=5000, |{\bf a}_p| =1 \textrm{mm}/s^2,  |{\bf a}_g| =-0.4 \textrm{mm}/s^2, \gamma = 0.5, R = 0.03\textrm{mm}, R_{\max}=10\textrm{mm},  R_{\min}=0.5\textrm{mm},  \rho_0 \approx 0.05 /\textrm{mm}^2, \rho_1\approx 5.3 /\textrm{mm}^2$, one obtains a satisfactory simulation of the icicle clustering with physical quantities comparable to the observed ones. In our experiments it is not possible to directly measure the perceptive radius which can only work in reality as a useful phenomenological parameter to describe the chemotaxis of Paramecium, and it is also difficult to check the state-selecting probability.  Nevertheless, the maximum perceptive radius $R_{\max}$ can be connected to the measurable spacing between adjacent icicle clusters (see the next subsection), and there are other measurable and testable physical quantities, especially those characteristic velocities and velocity distributions.  

\subsection{``phase" diagrams for icicle clustering}
~~~~~~~~~~~~~~~~~~~~~~~~~~~~~~~~~~~~~~~

\begin{figure}[h!]
\centering
\includegraphics[width=1.0 \linewidth]{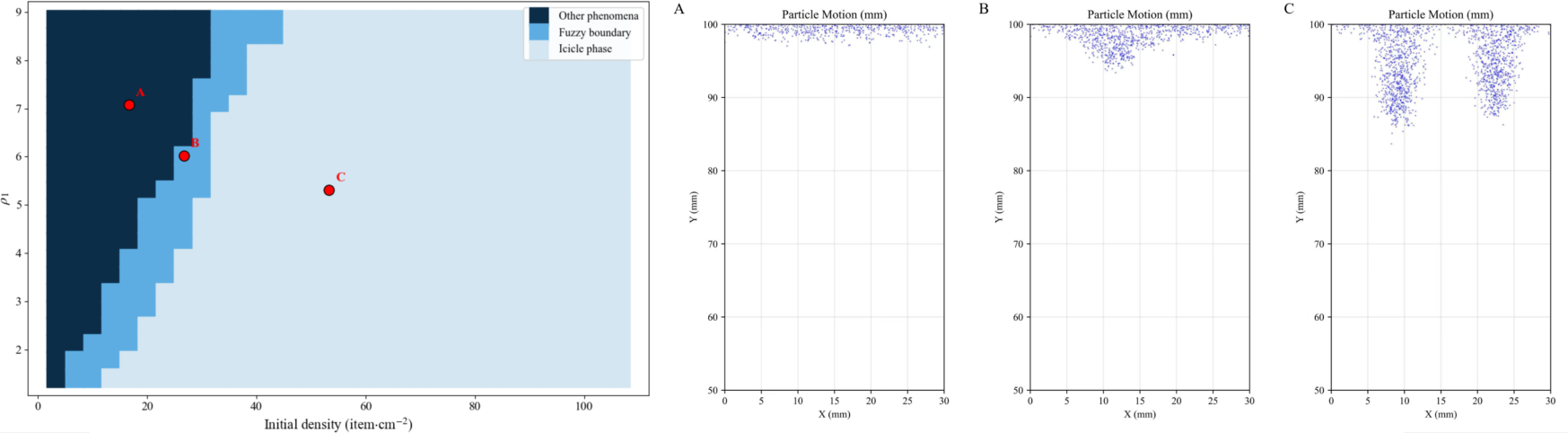}
\caption{Left: ($\rho_1 - n_0$) phase diagram for the icicle clustering ; Right: Paramecium density patterns A, B and C representing three corresponding regions labelled in the ($\rho_1 - n_0$) phase diagram. }\label{fig4-6}
\end{figure}

\begin{figure}[h!]
\centering
\includegraphics[width=1.0 \linewidth]{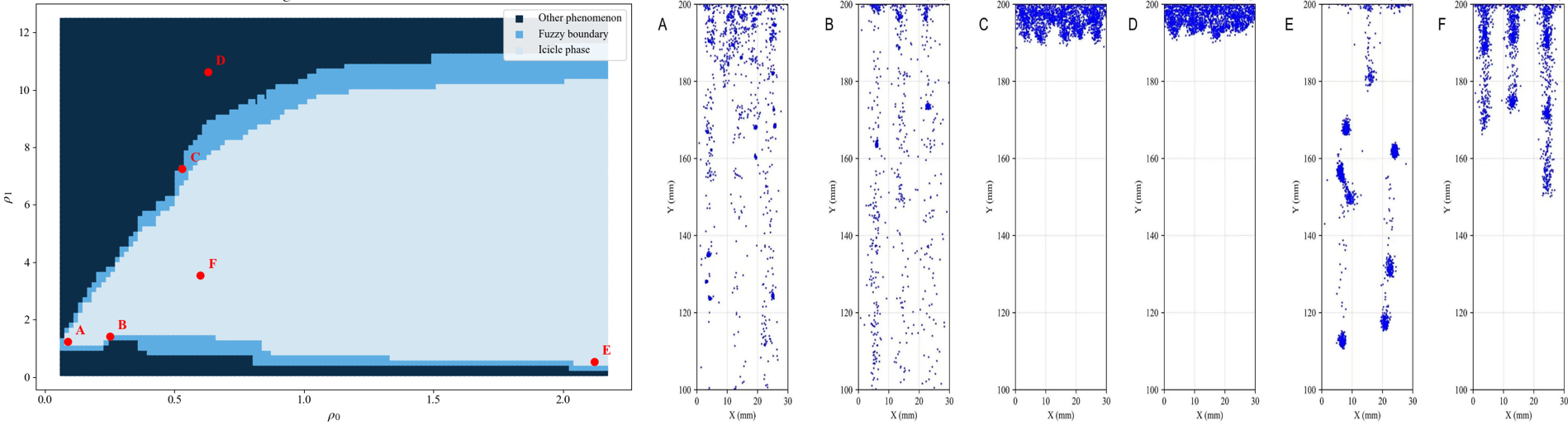}
\caption{Left: ($\rho_1 - \rho_0$) phase diagram for the icicle clustering ; Right: Paramecium density patterns A-F representing six corresponding regions labelled in the ($\rho_1 - \rho_0$) phase diagram.}\label{fig4-7}
\end{figure}

As we have demonstrated from both experiments and simulations,  the icicle clustering of a Paramecium swarm has a distinct characteristic pattern which may be identified as a ``phase" of their collective motions, using statistical physics terms such as ``state" variables. Take the number of population of  a Paramecium swarm $N$, or the initial density $n_0 \equiv N/A$ ($A$ is the area of the chamber) as an example -- for the ``icicle phase" to appear, $n_0$ cannot be too small; on the other hand, a finite-size chamber can only accommodate finite number of Paramecia. Therefore one would expect that the icicle clustering occur only for $n_0$ being in the range $(n_{\min}, ~n_{\max})$. Note that it is difficult to determine $n_{\max}$ in both experiments and simulations, due to biological conditions and computational limitations, while $n_{\min}$ can be obtained from the ($\rho_1 - n_0$) phase diagram for the icicle clustering as shown in Fig.\ref{fig4-6}. Similarly, a ($\rho_1 - \rho_0$) phase diagram for the icicle clustering and its representative density patterns are shown in Fig.\ref{fig4-7}
The above ($\rho_1 - n_0$) and ($\rho_1 - \rho_0$) phase diagrams illustrate the important roles that $n_0, \rho_0$ and $\rho_1$ play in the phase transitions for the icicle clustering -- besides the initial density $n_0$, two critical densities $\rho_0$ and $\rho_1$, which are related to the perceptive radius and the state-selecting probabilities respectively, determine the occurrences of the icicle clustering in our simulations.

\begin{figure}[h!]
\centering
\includegraphics[width=1.0 \linewidth]{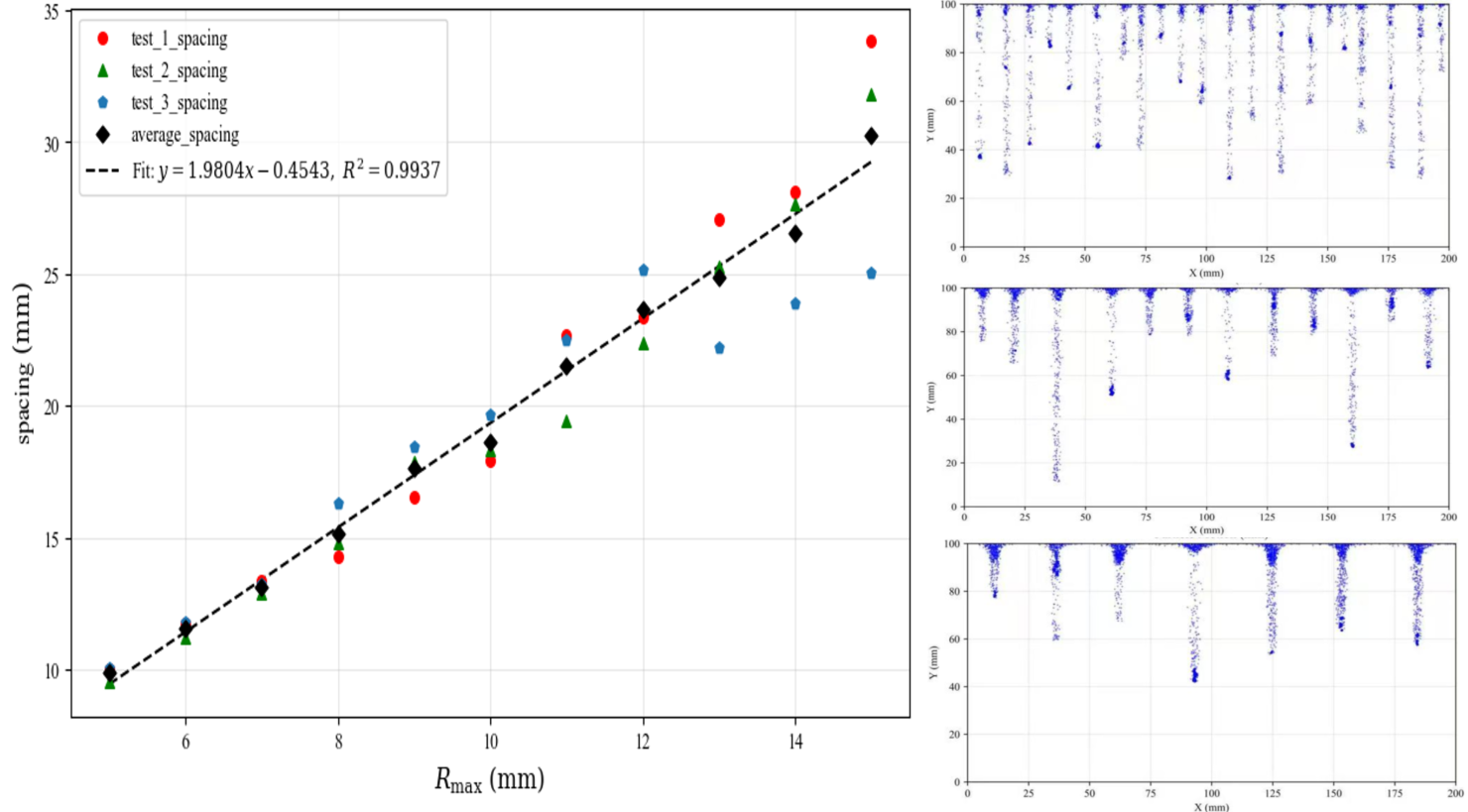}
\caption{Left: Relation between the icicle spacing and the the maximum perceptive radius $R_{\max}$. Three  MD tests are performed and an average spacing is obtained for each value of $R_{\max}$ ranging from 5mm to 15mm; Right: Three examples of density diagrams of icicle clustering illustrate how the spacing increases with $R_{\max}$. $R_{\max} =$ 5mm, 10mm and 15mm, respectively (from top to bottom).}\label{fig4-8}
\end{figure}

The spacings between two adjacent icicles is another interesting scale related to the collective motions of the organism.  From the MD simulations, we found that the maximum perceptive radius $R_{\max}$ is the most relevant quantity in determining these spacings. Fig.\ref{fig4-8} shows how the average spacing of icicle clusters changes as $R_{\max}$ increases and the density diagrams of icicle clustering from three selected examples. Three tests are performed and an average spacing is obtained for each value of $R_{\max}$ ranging from 5mm to 15mm. The maximum perceptive radius $R_{\max}$, which was previously treated as a phenomenological parameter for describing chemotaxis, has now become ``visualized" through its correlation with the spacing of icicle clustering. 
The linear relation between the icicle spacing and the maximum perceptive radius $R_{\max}$ can also be obtained by the following statistical mechanics arguments: by definition the maximum perceptive radius $R_{\max}$ is the force range of the attraction between any two Paramecia, since this attraction can be considered as a finite-range force.  Let the width of the chamber be $L$. The maximal number of icicle clusters should be $N_{\max} = L/(2R_{\max})$, otherwise the minimal spacing between two clusters would be less than $2R_{\max}$, causing them to merge into one. Therefore the number of icicle clusters should be 
\begin{equation}
N_c \leqslant N_{\max} = \frac{L}{2R_{\max}}
\end{equation}
which is consistent with the linear relation from Fig.\ref{fig4-8}, since the average spacing $D = L/N_{\max} =  2R_{\max}$, is close to the slope of the fitting line, $D = 1.9804 R_{\max} - 0.4543$. 

Note that the estimation above is only for the regular cases in which there is no merging or distortion for the icicle clusters. For more complicated situations, those icicles may deform and merge, so the realization of $N_{\max} = L/(2R_{\max})$ in experiments is affected by other factors. For instance, a relatively large fluctuation of Paramecium's velocity distribution might cause the clusters to merge further into bigger ones,  and consequently change the number of clusters and the spacings.  This could explain why the icicle clusters observed in experiments are not always uniformly distributed with a single spacing,  $D =  2R_{\max}$,  which is supposed to be a constant for the Paramecium subspecies used in experiments.   
More precisely,  one may introduce two quantities with dimension of energy, $\sigma$ and $\epsilon$, to describe the ``surface energy" of clusters and the average activity of a Paramecium swarm which depend on the density and velocity distributions of the organism, and use dimensional analysis to write
\begin{equation}
 N_c \sim N_{\max} F\left(\frac{\epsilon}{\sigma}\right) = \frac{L}{2R_{\max}} F\left(\frac{\epsilon}{\sigma}\right)
 \end{equation} 
where $F(\epsilon/\sigma)$ is a function of the dimensionless ratio $\epsilon/\sigma$ to be determined by experiments. A possible and simple form of $F$ is $F(\epsilon/\sigma) \sim e^{-\epsilon/\sigma}$ which has the expected asymptotic behaviors at limits $ \epsilon \rightarrow 0$ or $\infty$, and/or $\sigma \rightarrow \infty$ or $0$, $N_c \rightarrow N_{\max}$ or 0. 

\vspace{0.5cm}
We conclude with a few remarks on the similarities and distinctions between horizontal and vertical clustering phenomena. As outlined in Section 2, single-center horizontal aggregation does not universally occur; partial or multi-center clusters arise with certain probabilities under identical experimental setups. Our speculation is that these variabilities originate from initial conditions, especially the magnitude of initial spatial and velocity fluctuations within the Paramecium suspension. More specifically, even when a Paramecium culture is prepared to an average uniform density, stochastic deviations in cell positions and velocities are unavoidable. For a perfectly homogeneous population distribution across phase space, spontaneous cluster formation would require an extremely long timescale -- even in the presence of intercellular chemotactic attractions. This draws an analogy to astrophysical structure formation: uniform interstellar dust and gas cannot collapse into stellar structures without density perturbations exceeding the Jeans length \cite{Binney2011}. In contrast, vertical icicle clustering relies on two distinct driving factors: gravitational orientation and the air-water interface, which acts as a natural aggregation substrate. Paramecium density accumulates strongly along this boundary layer, ultimately triggering the downward-extending icicle collective pattern.

\section{Conclusion and discussion}
~~~~~~~~~~~~~~~~~~~~~~~~~~~~

In this article, we report a novel collective aggregation behavior exhibited by Paramecium. Though the emergent icicle dynamics appear intricate, we demonstrate that they can be fully interpreted and quantitatively recapitulated via MD simulations. Our numerical algorithm adopts an \textit{active sensing-motility actuation} framework and integrates three core behavioral modules from the paramecian action system: chemotaxis, negative gravitaxis, and the avoiding reaction. This multi-component modeling strategy is readily generalizable for analyzing collective motions of other motile microorganisms.

Notably, Paramecium only relies on a small repertoire of stereotyped responses with fixed probabilistic activation rules. This simplicity is the key factor enabling stable, repeatable observation of complex self-organized patterns (such as icicle clusters) in laboratory assays, as well as their faithful numerical reproduction. This feature further permits the construction of a quantitative predictive model for paramecian collective dynamics.

We also acknowledge several limitations of the current study. Our experimental platform operates under quasi-two-dimensional conditions, while all corresponding simulations are strictly confined to two dimensions; boundary effects and Paramecium's positional overlap therefore require deliberate treatment. In addition, hydrodynamic back-reaction exerted by the surrounding fluid on swimming organisms is omitted from our simulation framework. The strong consistency between simulated outputs and experimental measurements validates this simplifying assumption. Nevertheless, sustained hydrodynamic perturbations may eventually induce prominent fluid convection or turbulence, which would drastically alter cluster morphology. It is also interesting to consider the hydrodynamic limit of the organism particles when their density is large enough and study the clustering phenomena from the point view of plume formation -- a column of Paramecium ``fluid" moves in water with certain momentum. Such fluid-particle and fluid-fluid coupled collective phenomena will be systematically explored in a dedicated follow-up study.

\section*{Appendix: Methods}
~~~~~~~~~~~~~~~~~~~~~~~~

Prior to experiments, Paramecium (P.caudatum) is cultured in lab with standard procedures (grown in boiled hay infusion plus milk). Its growth rates are monitored and experiments start when the population is in the fast-growing stage of the growth curve (before saturation is reached). This is for selecting as many as possible organisms with maximal activity. Microfiltration papers (150-, 300- and 500-mesh) are used to remove impurities and produce Paramecium solutions with different densities. Organisms are transferred directly into observation chambers (with sizes ranging from 1.0 mm to 20 mm). The large ones are formed from two polymethyl methacrylate (PMMA) slides separated by another PMMA spacer ($10 \sim 20$ mm thick) while the small ones are formed by gluing two optical glasses together ($1.0 \sim 1.8 $ mm thick ) with hot-melt adhesive. A Nikon MC105mm 1:2.8 VR S micro lens is attached to a Nikon Z5 camera for videotaping with large fields of view, and a Zeiss camera lens (Axiocam 208) is combined with an inverted microscope (Jiangnan XD202) to observe the motions and interactions of small numbers of Paramecia.    

Prior to videotaping, optical distortion from the macro lens is evaluated using a dot-array calibration board captured from multiple angles. Mean reprojection error (0.0138 px) and overall RMS error (0.4449 px) are deemed negligible for our experiments. The calibration coefficient calib (mm/px) is derived for subsequent unit conversion. To estimate the high density of Paramecium solution required for icicle formation, samples are diluted until overlapping cells rarely exceed three per frame. Blob area distributions are analyzed via a Gaussian mixture model comprising three components (non-overlapping, double-overlap, triple-overlap), with sparse large blobs extrapolated linearly. The resulting density is the order of 10${}^3$ individuals/mm${}^3$ (range: 7000 $\sim$ 9000 /mm${}^3$).
Under conditions without visual overlap, each binarized video frame is processed to identify blobs and compute their geometric centroids. Trajectories are linked across frames using trackpy.link\_df, yielding high-accuracy tracking data. Instantaneous velocity is obtained by smoothing raw coordinate sequences with a Savitzky-Golay filter (window length: 15 frames; polynomial order: 3) and taking the first derivative. Physical velocity (mm/s) is calculated using calib (0.021845 mm/px) and frame rate (59.94 fps).

\vspace{0.2cm}

\ack{~~~ We thank Dr Fanlong Meng, Dr Guangyin Jing and Dr Hao Wu for valuable discussions. QZH and CX are supported by the Startup Grants 30804328 and 30804317 respectively from Minjiang University.  CX is also supported by the research grant from the Xiamen Xunjie Experimental Technology Co., Ltd. (Reg. No: 2024350104003116, Fujian Provincial Department of Science and Technology).  }



\data{~~~ Data and videos from both experiments and simulations are available upon request.}


\bibliographystyle{unsrt}   
\bibliography{Paramecium-bibliography}

@ARTICLE{Bouhouche2022,    
AUTHOR={Bouhouche, K.  and Valentine, M. S.  and Le Borgne, P.  and Lemullois, M.  and Yano, J.  and Lodh, S.  and Nabi, A.  and Tassin, A. M.  and Van Houten, J. L. },           
TITLE={Paramecium, a Model to Study Ciliary Beating and Ciliogenesis: Insights From Cutting-Edge Approaches},        
JOURNAL={Frontiers in Cell and Developmental Biology},        
VOLUME={Volume 10 - 2022},
YEAR={2022},
URL={https://www.frontiersin.org/journals/cell-and-developmental-biology/articles/10.3389/fcell.2022.847908},
DOI={10.3389/fcell.2022.847908},
ISSN={2296-634X}}

@article{Valentine2021,
  title={Using paramecium as a model for ciliopathies},
  author={Valentine, Megan and Van Houten, Judith},
  journal={Genes},
  volume={12},
  number={10},
  pages={1493},
  year={2021},
  publisher={MDPI}
}

@article{Wu2022,
  title={Recent process in microrobots: from propulsion to swarming for biomedical applications},
  author={Wu, Ruoxuan and Zhu, Yi and Cai, Xihang and Wu, Sichen and Xu, Lei and Yu, Tingting},
  journal={Micromachines},
  volume={13},
  number={9},
  pages={1473},
  year={2022},
  publisher={MDPI}
}

@article{Hammond2025,
author = {Hammond, Charles R. and Hernández, Misael Sebastián Gradilla and Loge, Frank J.},
title = {Microalgal-bacterial aggregates for wastewater treatment: Origins, challenges, and future directions},
journal = {Water Environment Research},
volume = {97},
number = {2},
pages = {e70018},
doi = {https://doi.org/10.1002/wer.70018},
url = {https://onlinelibrary.wiley.com/doi/abs/10.1002/wer.70018},
eprint = {https://onlinelibrary.wiley.com/doi/pdf/10.1002/wer.70018},
year = {2025}
}

@article{Wang2024,
  title={Engineering microbial consortia as living materials: advances and prospectives},
  author={Wang, Shuchen and Zhan, Yuewei and Jiang, Xue and Lai, Yong},
  journal={ACS synthetic biology},
  volume={13},
  number={9},
  pages={2653--2666},
  year={2024},
  publisher={ACS Publications}
}

@article{Webster2023,
  title={Biohybrid robots: recent progress, challenges, and perspectives},
  author={Webster-Wood, Victoria A and Guix, Maria and Xu, Nicole W and Behkam, Bahareh and Sato, Hirotaka and Sarkar, Deblina and Sanchez, Samuel and Shimizu, Masahiro and Parker, Kevin Kit},
  journal={Bioinspiration \& biomimetics},
  volume={18},
  number={1},
  pages={015001},
  year={2023},
  publisher={IOP Publishing}
}

@article{Jiang2023,
  title={An adaptive decentralized control strategy for deployment and aggregation of swarm robots based on bacterial chemotaxis},
  author={Jiang, Laihao and Mo, Hongwei and Tian, Peng},
  journal={Applied Intelligence},
  volume={53},
  number={10},
  pages={13018--13036},
  year={2023},
  publisher={Springer}
}

@article{Bruckner2024,
  title={Learning dynamical models of single and collective cell migration: a review},
  author={Br{\"u}ckner, David B and Broedersz, Chase P},
  journal={Reports on Progress in Physics},
  volume={87},
  number={5},
  pages={056601},
  year={2024},
  publisher={IOP Publishing}
}

@article{Buttenschon2020,
  title={Bridging from single to collective cell migration: A review of models and links to experiments},
  author={Buttensch{\"o}n, Andreas and Edelstein-Keshet, Leah},
  journal={PLoS computational biology},
  volume={16},
  number={12},
  pages={e1008411},
  year={2020},
  publisher={Public Library of Science San Francisco, CA USA}
}

@book{Jennings1906,
  title     = {Behavior of the lower organisms},
  author    = {Jennings, H. S.},
  year      = {1906},
  publisher = {The Columbia University Press; The Macmillan Company},
  address   = {New York}
}

@book{Wichterman2012,
  title={The biology of Paramecium},
  author={Wichterman, Ralph},
  year={2012},
  publisher={Springer science \& business media}
}

@article{VanHouten2023,
  title={A review for the special issue on Paramecium as a modern model organism},
  author={Van Houten, Judith},
  journal={Microorganisms},
  volume={11},
  number={4},
  pages={937},
  year={2023},
  publisher={MDPI}
}

@article{Long2023,
  title={Paramecium genetics, genomics, and evolution},
  author={Long, Hongan and Johri, Parul and Gout, Jean-Francois and Ni, Jiahao and Hao, Yue and Licknack, Timothy and Wang, Yaohai and Pan, Jiao and Jim{\'e}nez-Mar{\'\i}n, Berenice and Lynch, Michael},
  journal={Annual review of genetics},
  volume={57},
  number={1},
  pages={391--410},
  year={2023},
  publisher={Annual Reviews}
}

@article{Fukui1985,
  title    = {Negative Geotactic Behavior of \textit{Paramecium Caudatum} is Completely Described by the Mechanism of Buoyancy-Oriented Upward Swimming},
  author   = {Fukui, Keiji and Asai, Hiroshi},
  journal  = {Biophysical Journal},
  volume   = {47},
  number   = {4},
  pages    = {479--482},
  year     = {1985},
  publisher = {Elsevier},
  doi      = {10.1016/S0006-3495(85)83940-0}
}

@article{Nash2010,
  title={Run-and-Tumble Particles with Hydrodynamics: Sedimentation, Trapping, and Upstream Swimming},
  author={Nash, RW and Adhikari, R and Tailleur, J and Cates, ME},
  journal={Physical review letters},
  volume={104},
  number={25},
  pages={258101},
  year={2010},
  publisher={APS}
}

@article{Solon2015,
  title={Active brownian particles and run-and-tumble particles: A comparative study},
  author={Solon, Alexandre P and Cates, Michael E and Tailleur, Julien},
  journal={The European Physical Journal Special Topics},
  volume={224},
  number={7},
  pages={1231--1262},
  year={2015},
  publisher={Springer}
}

@article{Ishikawa2024,
  title={Fluid dynamics of squirmers and ciliated microorganisms},
  author={Ishikawa, Takuji},
  journal={Annual Review of Fluid Mechanics},
  volume={56},
  number={1},
  pages={119--145},
  year={2024},
  publisher={Annual Reviews}
}

@article{Iwatani2007,
title = {A CELLULAR AUTOMATON MODEL FOR COLLECTIVE MOTION OF MICROORGANISMS},
journal = {IFAC Proceedings Volumes},
volume = {40},
number = {9},
pages = {161-166},
year = {2007},
note = {11th IFAC Symposium on Large Scale Complex Systems Theory and Applications},
issn = {1474-6670},
doi = {https://doi.org/10.3182/20070723-3-PL-2917.00026},
url = {https://www.sciencedirect.com/science/article/pii/S1474667015327087},
author = {Yasushi Iwatani and Koichi Hashimoto and Yuki Deguchi}
}

@article{Ogata2008,
  title={Adaptation-induced collective dynamics of a single-cell protozoan},
  author={Ogata, Maiko and Hondou, Tsuyoshi and Hayakawa, Yoshinori and Hayashi, Yoshikatsu and Sugawara, Ken},
  journal={Physical Review E—Statistical, Nonlinear, and Soft Matter Physics},
  volume={77},
  number={1},
  pages={011917},
  year={2008},
  publisher={APS}
}

@article{Ooya1992,
  title={Gravity-induced changes in propulsion of Paramecium caudatum: a possible role of gravireception in protozoan behaviour},
  author={Ooya, Mayumi and Mogami, Yoshihiro and Izumi-Kurotani, Akemi and Baba, Shoji A},
  journal={Journal of experimental biology},
  volume={163},
  number={1},
  pages={153--167},
  year={1992},
  publisher={The Company of Biologists Ltd}
}

@article{Roberts2010,
    author = {Roberts, A. M.},
    title = {The mechanics of gravitaxis in Paramecium},
    journal = {Journal of Experimental Biology},
    volume = {213},
    number = {24},
    pages = {4158-4162},
    year = {2010},
    month = {12},
    issn = {0022-0949},
    doi = {10.1242/jeb.050666},
    url = {https://doi.org/10.1242/jeb.050666},
    eprint = {https://journals.biologists.com/jeb/article-pdf/213/24/4158/1432250/4158.pdf},
}

@article{Romanczuk2012,
  title={Active Brownian particles: From individual to collective stochastic dynamics},
  author={Romanczuk, Pawel and B{\"a}r, Markus and Ebeling, Werner and Lindner, Benjamin and Schimansky-Geier, Lutz},
  journal={The European Physical Journal Special Topics},
  volume={202},
  number={1},
  pages={1--162},
  year={2012},
  publisher={Springer}
}

@article{Brette2021,
  title={Integrative Neuroscience of Paramecium, a ``Swimming Neuron"},
  author={Brette, Romain},
  journal={eNeuro},
  volume={8},
  number={3},
  pages={ENEURO.0018--21.2021},
  year={2021},
  month={6},
  day={7},
  publisher={Society for Neuroscience},
  doi={10.1523/ENEURO.0018-21.2021},
  pmid={33952615},
  pmc={PMC8208649}
}

@article{Elices2023,
  title={An electrophysiological and kinematic model of Paramecium, the “swimming neuron”},
  author={Elices, Irene and Kulkarni, Anirudh and Escoubet, Nicolas and Pontani, L{\'e}a-Laetitia and Prevost, Alexis Michel and Brette, Romain},
  journal={PLoS Computational Biology},
  volume={19},
  number={2},
  pages={e1010899},
  year={2023},
  publisher={Public Library of Science San Francisco, CA USA}
}

@book{Binney2011,
  title={Galactic dynamics},
  author={Binney, James and Tremaine, Scott},
  year={2011},
  publisher={Princeton university press}
}




\end{document}